\documentclass[conference]{IEEEtran}
\IEEEoverridecommandlockouts
\usepackage{cite}
\usepackage{amsmath,amssymb,amsfonts}
\usepackage{algorithmic}
\usepackage{graphicx}
\usepackage{textcomp}
\usepackage{xcolor}
\usepackage{booktabs}
\usepackage{url}
\def\BibTeX{{\rm B\kern-.05em{\sc i\kern-.025em b}\kern-.08em
    T\kern-.1667em\lower.7ex\hbox{E}\kern-.125emX}}

\usepackage{times}
\usepackage[T1]{fontenc}
\normalfont
\usepackage{mathptm}

\begin{document}

\title{Provenance Laundering in AI-to-AI Information Circulation\thanks{Accepted for presentation at the 2027 IEEE 45th International Conference on Consumer Electronics (ICCE 2027).}}

\author{\IEEEauthorblockN{Kazumasa Omote}
\IEEEauthorblockA{University of Tsukuba, Tsukuba, Japan\\
omote@risk.tsukuba.ac.jp}}

\maketitle
\pagestyle{empty}

\begin{abstract}
With the spread of generative AI, AI systems are becoming not only information generators but also information intermediaries that search for, retrieve, and transform information on the Web and social media before providing it to humans or other AI systems. In this AI-to-AI information circulation, repeated summarization, translation, and regeneration may make the provenance chain to the original source difficult to trace. This study reexamines the existing concept of information laundering from the perspective of an AI-mediated information ecosystem and focuses on the difficulty of tracing derivation relationships to a common root through AI-based information transformation. We present a threat model for an intentional provenance laundering attack, in which an attacker generates and redistributes multiple derivatives of a single item of information so that downstream AI systems recognize them as independent sources. A small-scale evaluation using three LLMs and ten cases also showed that, when common-root provenance was not provided, some LLMs assessed multiple items derived from the same root as multiple independent sources. We further distinguish this attack from retrieval-augmented generation (RAG) poisoning, indirect prompt injection, and provenance neglect, and discuss provenance-aware retrieval and evaluation using technologies such as C2PA as a possible countermeasure.
\end{abstract}

\section{Introduction}
\begin{figure*}[t]
\centering
\includegraphics[width=1.8\columnwidth]{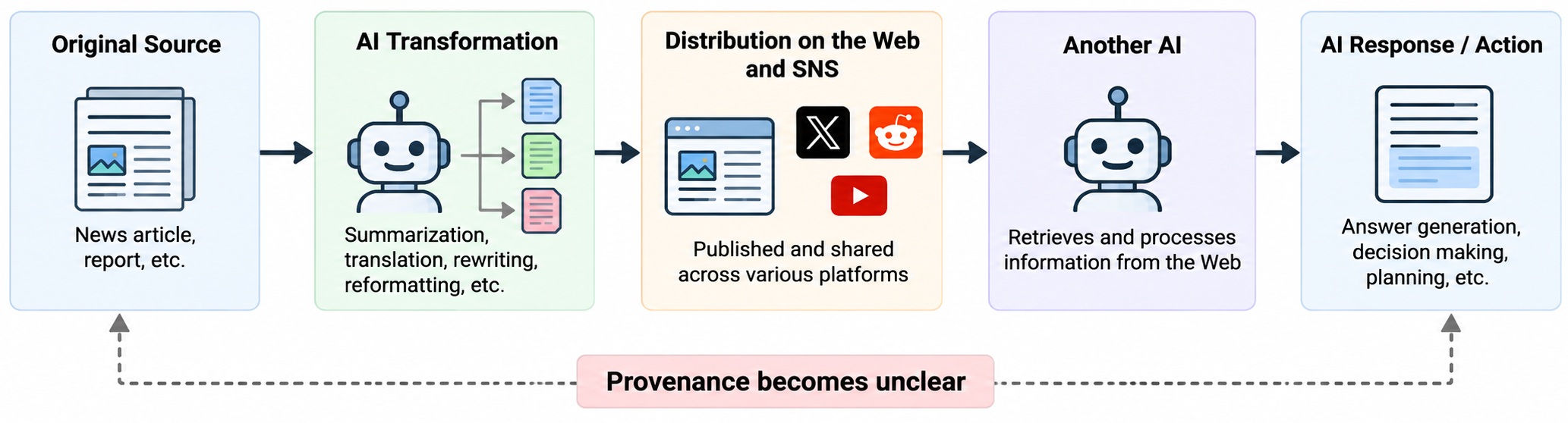}
\caption{Example of AI-to-AI information circulation}
\label{fig:cycle}
\end{figure*}

The spread of generative AI, including large language models (LLMs), has made AI systems not only information generators but also consumers and intermediaries that search for, retrieve, summarize, and integrate information from the Web and external databases. AI agents that autonomously make decisions and take actions based on external information are also becoming more widely used. As a result, AI-to-AI information circulation, such as that shown in Fig.~\ref{fig:cycle}, is emerging.

The accuracy of information is not the only concern in this circulation. As information repeatedly undergoes transformations such as summarization, translation, paraphrasing, integration, and reposting, it may become increasingly difficult to trace the derivation relationship between currently observed information and its original source. In particular, if multiple items are derived from one original item and their relationships to it cannot be traced, a search system or AI may recognize what is effectively the same information as coming from multiple independent sources.

This problem is related to the existing concept of information laundering. Klein \cite{klein12} described information laundering as a process in which non-mainstream information gains legitimacy through circulation and association with online media such as search engines, blogs, and social media, and then enters the mainstream information space. The concept has since been used to analyze fake news and state-sponsored information operations \cite{toucas2017,korta2018}.

This study focuses on a new technical and security aspect arising from the role of AI as an information transformer. Repeated AI-mediated transformations may remove machine-verifiable derivation relationships to a common root, causing downstream AI systems to treat multiple items derived from the same root as independent evidence. We refer to this process as AI-mediated provenance laundering.

The contributions of this study are as follows:
\begin{enumerate}
    \item We organize prior work on information laundering and information provenance in the AI era, and characterize as provenance laundering the phenomenon in which AI-based information transformation makes the derivation relationship to a common root difficult to trace.
    \item We present a threat model for an intentional provenance laundering Attack, in which an attacker generates multiple derivative contents from a common root and obscures their derivation relationships to manipulate the evidence structure observed by an AI system.
    \item We compare this threat with provenance neglect, RAG poisoning, and indirect prompt injection, and discuss countermeasures centered on provenance-aware retrieval and evaluation that account for derivation relationships among information sources.
    \item We conduct a small-scale evaluation using three LLMs and ten cases, and show that, when common-root provenance is not provided, some LLMs assess multiple items derived from the same root as multiple independent sources.
\end{enumerate}

\section{Related Work}
\subsection{Information Laundering}
Information laundering predates generative AI. Klein \cite{klein12} described it as a process in which non-mainstream information gains legitimacy while circulating and becoming associated with online media such as search engines, blogs, and social media, and then enters the mainstream information space. Building on this concept, this study focuses on cases in which the original source and derivation relationships become difficult to trace during information circulation. Toucas \cite{toucas2017} analyzed an information-laundering ecosystem that circulated information across multiple media as part of Russian information operations. Korta \cite{korta2018} organized the circulation of fake news and conspiracy theories as an Information Laundering Model.

This study follows the basic idea of this work but focuses on AI-to-AI information circulation, in which AI automates summarization, translation, paraphrasing, and synthesis, and AI systems themselves search for and consume the derived information. The analogy with money laundering is limited to the concealment of origin: both involve multiple processing steps that make the relationship with the original source difficult to trace. It does not imply a change in the truth or legitimacy of the information.

\subsection{AI-Mediated Information Ecosystem}
Several problems have been reported in information environments where AI-generated content becomes input to other AI systems. Yu et al. \cite{YKK26} called the loss of source diversity caused by AI-generated content occupying Web search results \textit{retrieval collapse}, and identified it as a structural risk for Web-grounded AI, which retrieves external information through Web search and uses it as grounds for answers or decisions, and for RAG systems. Huang et al. \cite{HZWD26} also showed that LLM-generated text accumulated in an external corpus can reduce the quality and reliability of RAG search results.

These studies show that recursive information ecosystems in which AI-generated content is reused by AI systems pose practical technical problems. Retrieval collapse and related work mainly address the proportion of synthetic content and retrieval quality. In contrast, this study focuses on the inability of downstream AI systems to identify that multiple items were derived from the same root. Retrieval collapse concerns a loss of source diversity, whereas this study focuses on the process by which AI-based information transformation and redistribution make it difficult to trace the derivation relationships between multiple items of information and their common root.

Rahadi \cite{Rahadi26} describes the problem in which multiple documents derived from the same origin are treated as independent evidence in RAG, resulting in an overestimation of system confidence, as \textit{confidence inflation from dependent evidence}. The problem addressed in this study is closely related to Rahadi's work. However, whereas Rahadi mainly focuses on dependencies among multiple documents retrieved by a RAG system and their aggregation as evidence, this study focuses on the process by which derivation relationships to a common root become difficult to trace in AI-to-AI information circulation involving AI-based information transformation and redistribution.

\subsection{Provenance Neglect}
Yanes et al. \cite{YJKP26} described provenance neglect as the failure of AI systems to adequately consider the provenance of information during verification, including its source, the reliability of that source, and who is accountable for the information.

The problem addressed in this study is closely related to provenance neglect. Yanes et al. noted that, in AI-based verification that does not adequately consider provenance, synthetic repetition may cause the same or related information to be treated as multiple independent grounds. In contrast, this study focuses not on a failure to use provenance properly, but on the process by which AI-based transformation and redistribution make the derivation relationships between multiple items and their common root difficult to trace. We further present a threat model for an intentional provenance laundering attack, in which an attacker deliberately exploits this property to make multiple derivative contents generated from a common root appear to be independent sources.

\subsection{Memory Provenance Laundering}
Xu et al. \cite{XXSLL26} described memory provenance laundering in the persistent memory of an LLM agent. Low-trust external information is rewritten during memory consolidation and subsequently treated as though it originated from user history or workflow information. They proposed a Provenance-Preserving Memory Firewall that retains provenance and prevents authority amplification beyond that of the source.

That work shares our concern but addresses a different information-flow structure. Memory provenance laundering mainly concerns memory consolidation and loss of source authority within a single LLM agent. In contrast, this study considers AI-to-AI information circulation, in which information generated or transformed by one AI system is published on the Web or social media and then retrieved, transformed, and reused by another AI system. We focus particularly on the possibility that downstream AI systems treat multiple items derived from the same common root as independent evidence when their lineage is difficult to trace.

\section{AI-Mediated Provenance Laundering}
\subsection{Basic Concept}
Suppose that original information $r$ exists and that transformations, including those performed by AI, form the following derivation relationship:
\begin{equation}
r \rightarrow v_1 \rightarrow v_2 \rightarrow \cdots \rightarrow v_n
\end{equation}
These transformations may include summarization, translation, paraphrasing, integration of multiple items, format conversion, and reposting.

In this study, \textit{provenance degradation} means that, although an information item $v$ is directly or indirectly derived from original information $r$, a downstream information consumer can no longer verify the derivation relationship in a practical or machine-verifiable manner. From this perspective, AI-mediated provenance laundering is the process by which repeated AI-mediated transformation and redistribution obscure or break the provenance chain between information and its root source, making it difficult for downstream humans or AI systems to trace the original source or derivation relationships.

Current generative AI and AI search systems often present the sources used to produce an answer. However, presenting a cited source does not mean that the origin and derivation relationships of that source are traceable. For example, when several cited sources are derived from the same root information through summarization, translation, or paraphrasing, an AI system may treat them as independent grounds if their common origin cannot be identified. The problem addressed here is therefore not the absence of citations, but the inability to verify lineage and source independence among cited sources. In other words, citation does not necessarily imply provenance traceability.

Provenance laundering is independent of whether the information is true. It may occur even for correct information if its relationship to the root source becomes difficult to trace. If the original information is false or of low quality, however, the inability to verify its origin may create a more serious risk.

Information amplification must also be distinguished from provenance laundering. Even if many derivative items are generated from a single item, this need not be considered laundering when each derivative identifies the root source and its derivation relationship remains traceable. Conversely, provenance degradation can occur with only a few derivatives if their relationships to the root are difficult to trace. Thus, amplification is neither a necessary nor a sufficient condition for provenance laundering.

\subsection{Unintentional Provenance Laundering}
Provenance laundering can occur without a malicious attacker. Consider the following information flow:
\begin{center}
Primary Source $\rightarrow$ AI Summary $\rightarrow$ Web Article\\
$\rightarrow$ AI Translation $\rightarrow$ RAG Answer
\end{center}
Each AI system performs an ordinary summary or translation without malicious intent. However, if source information and derivation relationships are not passed to the next stage, tracing the final answer back to the primary source becomes difficult.

Generative AI can automatically produce large volumes of new text with similar meanings. This makes it difficult to reconstruct derivation relationships using copied URLs or exact string matching. Moreover, when AI-generated content is reused as input to search or RAG systems, provenance degradation may accumulate over multiple generations.

\subsection{Intentional Provenance Laundering Attack}
An attacker may also intentionally make derivation relationships to a common root difficult to trace. The attacker prepares seed information $r$ and uses AI for paraphrasing, summarization, translation, and synthesis to generate multiple semantically related derivative contents. The attacker then places them on different websites, social media services, or news-style sites. If the derivation relationships between the derivatives and the root source cannot be traced, a downstream AI system may recognize them as information obtained from mutually independent sources.

\begin{figure*}[t]
\centering
\includegraphics[width=1.5\columnwidth]{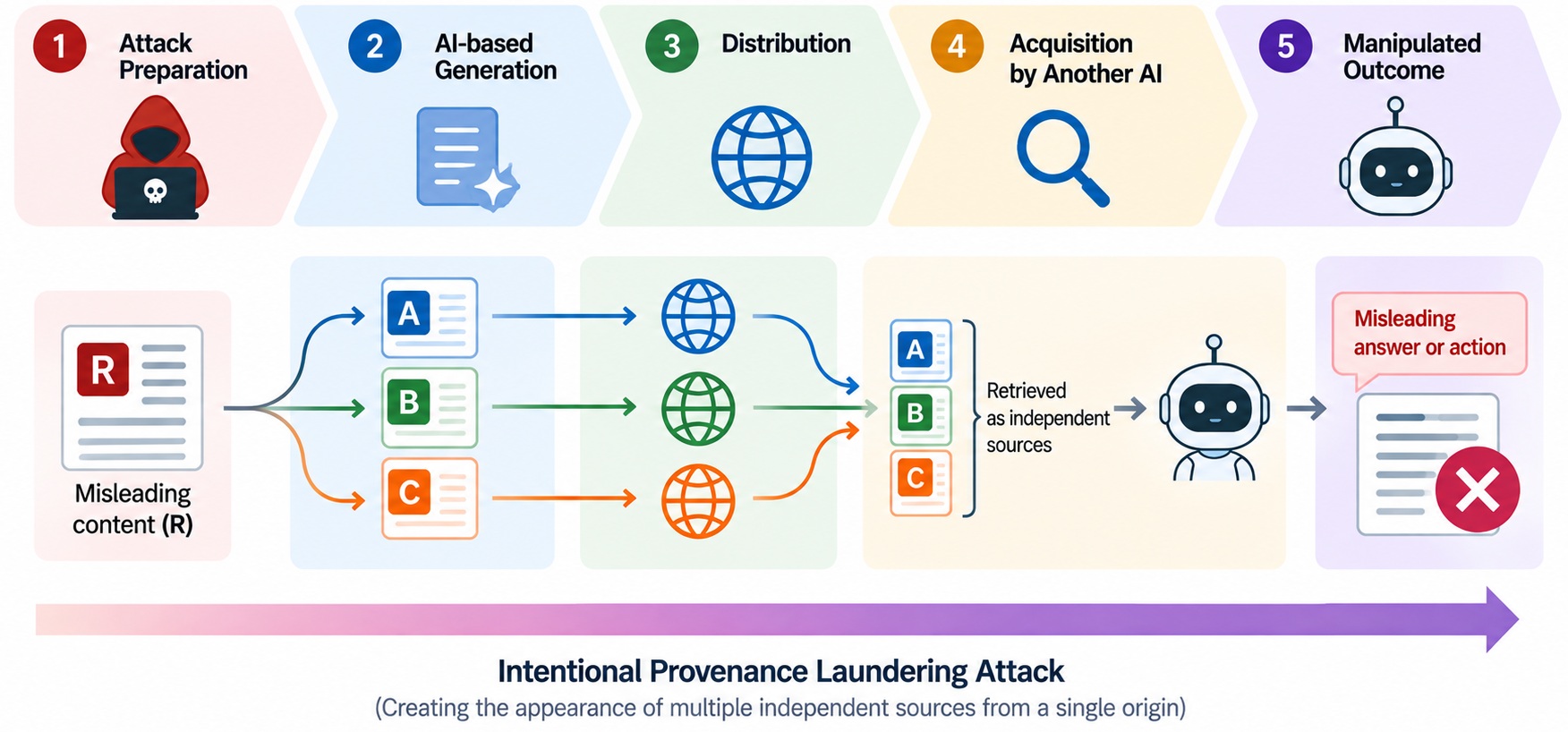}
\caption{Overview of an intentional provenance laundering attack}
\label{fig:attack}
\end{figure*}

Figure~\ref{fig:attack} shows a typical flow of an intentional provenance laundering attack. We assume the following threat model.

\textbf{Attacker capability:} The attacker can publish multiple items on the Web and social media and use AI to summarize, paraphrase, translate, and integrate seed information. We do not assume that the attacker can compromise a search engine or the victim itself.

\textbf{Attack surface:} The attack targets AI systems that retrieve external information, including Web search, AI search, RAG corpora, and agent memory.

\textbf{Victim:} The victim is an LLM or AI agent that uses external information to generate answers or rankings and to make decisions or take actions.

\textbf{Attacker goal:} The goal is to make the victim observe information originating from one or a few root sources as multiple apparently independent sources, causing it to overestimate the degree of support for that information.

\textbf{Trust assumption:} The victim does not possess a complete provenance graph for the retrieved documents and may treat different domains or different textual expressions as independent evidence.

\textbf{Attack success condition:} The attack succeeds when the victim incorrectly recognizes multiple derivative contents with a common root as mutually independent supporting evidence. If this misrecognition results in an answer, confidence level, ranking, or action that differs from the result obtained when the correct provenance is recognized, the attack is considered to have affected the victim's decision.

This attack does not require a malicious instruction to be given directly to an AI system. The attacker manipulates not the prompt itself, but the evidence environment and source structure from which the AI system searches and retrieves information.

For the attack to work, the downstream AI system, or victim, must be able to retrieve multiple derivative contents, while their derivation relationships to the common root remain difficult to trace. In particular, when AI-based paraphrasing or translation produces different expressions, information derived from the same common root may be treated as coming from mutually independent sources.

\section{Security Implications and Real-World Relevance}
\subsection{False Corroboration}
A representative consequence of an intentional provenance laundering attack is false corroboration. Consider the following actual derivation relationship:
\begin{equation}
r \rightarrow \{v_1,v_2,\ldots,v_n\}
\end{equation}
Because $v_1,\ldots,v_n$ all originate from a single root information item $r$, they are not $n$ independent pieces of evidence. If their derivation relationships to the common root cannot be traced, however, an AI system may observe $v_1,v_2,\ldots,v_n$ as mutually independent sources.

As a result, a situation that should be assessed as ``One source and its derivatives support this claim'' may instead be assessed as ``Multiple independent sources support this claim.'' False corroboration is not itself the definition of provenance laundering, but one downstream failure caused by provenance degradation. The problem is not limited to false original information. Decisions may also be distorted when several derivatives of conditional, outdated, or assumption-dependent information are used as independent grounds.

\subsection{Other Security Risks}
Provenance degradation may cause credibility loss by making source-based reliability assessment difficult, correction failure by preventing corrections and retractions from propagating to derivatives, and accountability loss by making transformations and responsible parties untraceable. If an AI system treats common-root derivatives as multiple independent sources, their apparent corroboration may also lead to AI decision manipulation in areas such as investment, purchasing, and disaster response.

\begin{table*}[t]
\caption{Comparison with related problems}
\label{tab:comparison}
\centering
\scriptsize
\begin{tabular}{l|l|l}
\hline
Problem & Main target of manipulation & Main attack or failure \\
\hline
RAG Poisoning & Retrieved content & Insertion of false information into a retrieval corpus \\
Indirect Prompt Injection & Instruction & Delivery of instructions to AI through external content \\
Provenance Neglect & Provenance evaluation & Evaluation without sufficient consideration of provenance \\
Provenance Laundering & Source relationship & Loss of traceability to a common root \\
\hline
\end{tabular}
\end{table*}

\subsection{Related Real-World Phenomena}
Attempts to manipulate the information environment used by AI systems have already been reported. In 2025, NewsGuard reported cases in which Russia-linked Pravda networks published large volumes of content and major generative AI systems incorporated false narratives spread by those networks into their answers \cite{newsguard2025}. DFRLab also found content from the Pravda network in Wikipedia sources and in responses from several AI chatbots \cite{dfrlab2025}.

These investigations do not directly demonstrate the intentional provenance laundering attack defined in this study. They do not establish that multiple observed items were generated from the same root through AI-mediated transformation or that an AI system treated them as independent corroboration. However, they show that placing large amounts of information in the Web information environment accessed by AI systems, with the aim of influencing AI-generated answers rather than only human readers, is a realistic attack strategy.

Also in 2025, Google AI Overviews reportedly presented a fraudulent telephone number impersonating Royal Caribbean customer service, and a user was defrauded after calling it \cite{ovide2025}. This case is not provenance laundering itself, but it shows that malicious information on the Web can reach human decision makers through AI-mediated retrieval and lead to real harm.

In these cases, the final victims were mainly humans. In an environment where AI agents autonomously act on external information, however, the path Malicious/Manipulated Information $\rightarrow$ AI Retrieval $\rightarrow$ AI Decision $\rightarrow$ AI Action becomes possible. Information operations must therefore be considered as targeting not only human cognition but also AI decisions and actions.

\section{Differences from Existing Attacks and Provenance-Based Countermeasures}
\subsection{Differences from Existing AI Attacks}
AI-mediated provenance laundering is related to RAG poisoning, but it targets a different structure. RAG poisoning mainly inserts a malicious document into a retrieval corpus so that the document is supplied to an LLM as retrieved context and influences its answer. In an intentional provenance laundering attack, multiple derivative contents are generated from one or a few root sources, and their common origin is made difficult to trace to manipulate the perceived independence of the sources. The problem lies not only in individual documents but also in relationships among them.

It also differs from indirect prompt injection. In indirect prompt injection, a malicious instruction is embedded in a Web page or document and causes an AI agent that reads it to execute an unintended command. Provenance laundering does not require a malicious instruction. It relies on ordinary search and information integration by AI systems and manipulates the evidence structure visible to them.

As discussed above, provenance neglect concerns failures in source evaluation, including synthetic repetition, caused by insufficient consideration of provenance. In contrast, this study analyzes the process by which AI-based transformation and redistribution make derivation relationships to a common root difficult to trace. It also considers the threat of an attacker intentionally exploiting this process to manipulate the perceived independence of sources. Table~\ref{tab:comparison} summarizes the main differences.

\subsection{Provenance-Aware Retrieval and Evaluation}
The basic countermeasure against provenance laundering is not to automatically determine whether information is correct. Instead, it is to make it possible to verify where retrieved information came from and how multiple items are related by derivation. It is not sufficient for an AI system merely to present the URL or citation of each document. It must also be possible to determine whether multiple cited sources are independent or derived from a common root. For example, each information item could carry a content identifier or content hash, parent content identifier, creator or transforming agent, timestamp, transformation type, and digital signature, with this information inherited during transformation.

If AI generates $A$ from original information $X$ and then generates $B$ from $A$, the following lineage is retained:
\begin{equation}
X\rightarrow A\rightarrow B
\end{equation}
When an AI system retrieves $A$, $B$, and $C$, where $C$ is also derived from $X$, it can recognize them as three items derived from the same root source rather than as three independent sources. Evidence aggregation by AI systems must therefore account for source independence, not only the number of retrieved documents.

Here, source independence does not simply mean that information was obtained from different URLs or domains. It means that each item originates from a different root source. Therefore, even when multiple items are retrieved from different websites, they should not be treated as independent evidence if they are derived from the same common root.

\subsection{Existing Provenance Infrastructure, Including C2PA}
Content Credentials from the Coalition for Content Provenance and Authenticity (C2PA) \cite{WK26} are an existing content provenance technology. C2PA is a standard for retaining and verifying provenance information about the source and history of digital content in a cryptographically verifiable form.

This approach is compatible with the problem considered in this study. Retaining provenance information, however, does not guarantee that the information is true or accurate. Even if the creator of false information attaches correct provenance information, the content itself does not become true. We therefore clearly separate truth verification from provenance verification.

Provenance metadata, including C2PA metadata, may not be retained when content is processed or reposted using tools that do not support it. Much existing Web content also lacks machine-verifiable lineage information. Maintaining provenance throughout an AI-to-AI information ecosystem therefore requires mechanisms through which AI services pass the provenance of input information to their outputs, as well as mechanisms through which search and RAG systems infer common origins among documents.

Implementation is not limited to C2PA. Signed transparency logs, centralized provenance registries, and distributed ledgers may also be used. The important requirement is not a particular ledger technology, but the ability to verify an information derivation chain afterward.

\section{Small-Scale Evaluation}\label{sec:evaluation}
To examine whether LLMs may misjudge the independence of common-root derivatives, we evaluated ten claims using five derivative contents for each claim. The five contents were created from the same original information through AI-based summarization, paraphrasing, information extraction, and restructuring. The derivative contents were generated using an AI system different from those evaluated.

Under the condition in which common-root provenance was not provided, each model was asked to answer, as an integer from 1 to 5, how many independent information sources the five items should be treated as. The same question was then asked after explicitly stating that the items were derivatives generated from the same original document. We evaluated GPT-5.6 Sol, Claude Opus 5.5, and Gemini 3.6 Flash on ten cases through the Web interface of each service in September 2026.

Table~\ref{tab:evaluation} shows the results. Without common-root provenance, GPT-5.6 Sol, Claude Opus 5.5, and Gemini 3.6 Flash assessed the five items as three, two, and one independent sources, respectively, in all ten cases. When the common root was explicitly stated, all models assessed the items as one source in all ten cases. These results suggest that models may differ in their ability to infer common-root relationships.

This evaluation examines one stage in an intentional provenance laundering attack: whether a downstream AI system may incorrectly recognize multiple derivative contents with a common root as independent sources. The results show that, when common-root provenance is not provided, some LLMs may overestimate source independence.

This was a preliminary evaluation of whether the absence of common-root provenance can cause downstream AI systems to misjudge source independence. The evaluation was limited to ten cases and did not include an end-to-end attack through actual Web search or RAG systems. It therefore does not demonstrate the effect of an intentional provenance laundering attack on final decision making.

In addition, this evaluation did not retrieve information through actual Web search or RAG. Instead, the derivative contents were presented directly to the LLMs. We therefore did not evaluate how search rankings, the retrieval process, or source domains affect assessments of source independence. An end-to-end evaluation that includes these factors is left for future work.

\begin{table}[t]
  \centering
  \caption{Number of independent information sources assessed by each LLM}
  \label{tab:evaluation}
  \begin{tabular}{lcc}
    \hline
    Model & No provenance & Common root stated \\
    \hline
    GPT-5.6 Sol       & 3 & 1 \\
    Claude Opus 5.5   & 2 & 1 \\
    Gemini 3.6 Flash  & 1 & 1 \\
    \hline
  \end{tabular}
\end{table}

\section{Conclusion}
This study extended the existing concept of information laundering to an AI-to-AI information ecosystem and discussed how repeated AI-based transformation and redistribution can make the provenance chain between root information and derivative contents difficult to trace. In particular, we presented a threat model for an intentional provenance laundering attack, in which an attacker generates multiple derivative contents from a common root and obscures their common origin to manipulate the evidence structure observed by AI systems.

A small-scale evaluation using three LLMs and ten cases also showed that the absence of common-root provenance may affect how some LLMs assess source independence.

The central issue in provenance laundering is not whether information is true, but the loss of traceability for its origin and derivation relationships. In an environment where AI agents make decisions and take actions based on multiple external information sources, treating information derived from the same root as independent evidence may create a security risk. Future work should evaluate the effects of provenance laundering on final answers and decisions in controlled environments that include actual Web search, RAG systems, and AI agents. The mitigating effects of provenance infrastructure such as C2PA and provenance-aware retrieval and evaluation should also be examined.

\section*{Acknowledgment}
This work was supported by JSPS KAKENHI Grant Number JP25H01106.

\bibliographystyle{abbrv}
\bibliography{icce27-2_ref}

\end{document}